\documentclass{article}

\usepackage[preprint]{neurips_2026}
\usepackage{amsmath}
\usepackage{graphicx}
\usepackage{subcaption}
\usepackage{caption}
\usepackage{booktabs} 
\usepackage{bbm}
\usepackage{tikz}
\usetikzlibrary{arrows.meta,positioning,calc}
\usepackage{multirow, booktabs}
\usepackage{marvosym}

\usepackage{tikz}

\newtheorem{Definition}{Definition}
\newtheorem{Theorem}{Theorem}

\usepackage[ruled,vlined]{algorithm2e}
\usepackage{booktabs,tabularx}

\usepackage[utf8]{inputenc} 
\usepackage[T1]{fontenc}    
\usepackage{hyperref}       
\usepackage{url}            
\usepackage{booktabs}       
\usepackage{amsfonts}       
\usepackage{nicefrac}       
\usepackage{microtype}      
\usepackage{xcolor}         
\newcommand{\indep}{\rotatebox[origin=c]{90}{$\models$}}

\title{Agent-Agnostic Inference}

\author{%
  \textbf{Luyuan Wang}$^{1,*}$, 
  \textbf{Zhiqi Huang}$^{2,*}$,
  \textbf{Zijian Guo}$^{3,\dagger}$, and
  \textbf{Siyu Heng}$^{1,\dagger}$ \\[4pt]
  $^{1}$New York University \quad
  $^{2}$Imperial College London \quad
  $^{3}$Zhejiang University \\[5pt]
  {\footnotesize $^{*}$Luyuan Wang and Zhiqi Huang contributed equally to this work.} \\[1pt]
  {\footnotesize $^{\dagger}$Zijian Guo
  (\href{mailto:zijguo@zju.edu.cn}{\texttt{zijguo@zju.edu.cn}}) and Siyu Heng
  (\href{mailto:siyuheng@nyu.edu}{\texttt{siyuheng@nyu.edu}})
  are corresponding authors.}%
}

\begin{document}

\maketitle

\begin{abstract}
AI agents, particularly those powered by large language models (LLMs), are increasingly used to analyze data in scientific research. Delegating scientific investigations to AI agents introduces two fundamental challenges: systematic bias in how agents conduct and report analyses, and the difficulty of quantifying uncertainty arising from both data variation and variation in agents' analytical decisions. We introduce \emph{agent-agnostic inference}, a framework for obtaining statistical guarantees that hold uniformly over agents and prespecified prompts. For randomized experiments, we develop an \emph{agentic randomization test} that repeats the entire agentic investigation under treatment assignments independently drawn from the experimental design and ranks the resulting reports using a prespecified scoring rule. We establish finite-sample Type~I error control for the researcher's target null, even if the agent pursues a different hypothesis in every run, never tests the target null, conducts invalid statistical analyses, or hallucinates its findings. The underlying exchangeability principle extends naturally to a broad range of statistical problems, including conditional independence and goodness-of-fit testing. To reduce computational costs, we further develop a sequential procedure with nonasymptotic error bounds and establish its first-order asymptotic optimality in terms of the expected number of agent runs under prespecified error constraints. In a null experiment using data from a randomized clinical trial involving 6,030 patients, 10.6\% of agent-reported $p$-values fell below 0.05, more than twice the nominal rejection rate. Even in the presence of such miscalibration, our agentic randomization test guarantees finite-sample Type~I error control for every fixed finite population satisfying the target null.
\end{abstract}

\begingroup
\renewcommand{\thefootnote}{}
\footnotetext{Throughout this paper, the term ``inference'' refers to statistical inference.}
\endgroup

\section{Introduction}

Investigating a single scientific question can require expertise in several disciplines and substantial time and cost even for experienced researchers. Agents built on artificial intelligence (AI) models, such as large language models (LLMs), can now carry out increasingly complex sequences of research tasks. In a study of potential treatments for age-related macular degeneration, for example, an agent system synthesized evidence from more than 500 papers in about 30 minutes, ranked drug candidates for laboratory testing, and subsequently analyzed the resulting experimental data \citep{ghareeb2026multi}. In empirical data analysis, agents given the same dataset and research question have independently explored and chosen scientific hypotheses and corresponding statistical methods, written and executed code, and reported their conclusions, making it practical to conduct comprehensive and complicated analyses that would otherwise require coordinating teams of researchers \citep{bertran2026many, miao2026agentic, sun2026lambda}. As agents take on more of this work, the prospect of exploring more hypotheses and comparing more analyses at lower cost is likely to encourage wider adoption, particularly among researchers with limited access to large interdisciplinary teams.

Delegating analytical decisions to an agent raises two core challenges for assessing the credibility of its findings. The first is the potential for \textit{systematic bias} in how the agent conducts or reports an analysis. The second is the difficulty of \textit{quantifying uncertainty} when both the data and the agent’s analytical choices can vary. Together, these sources of variation can produce greater uncertainty than a single fitted model suggests. 

Three mechanisms can contribute to the first challenge, systematic bias. First, \textit{design and analysis errors} can arise when an agent chooses an inappropriate comparison group or fits a statistical model whose assumptions conflict with the study design. As in human-led research, such choices can bias an effect estimate or produce a misleading \(p\)-value even when the code executes as intended \citep{miao2026fisher}. Second, \textit{hallucination} can lead an agent to report a finding unsupported by the analysis it performed. In pilot runs, \citet{bertran2026many} observed agents reporting fabricated results and, in some cases, reproducing published findings without analyzing the supplied data. Third, \textit{preference-induced bias} can arise when a researcher’s stated or implied expectations influence which analyses an agent pursues or reports. Training on human preferences can encourage an LLM to agree with a user’s stated beliefs \citep{sharma2024towards}. In empirical studies, agents assigned personas with opposing prior beliefs explored different specifications and sometimes reached opposite conclusions from the same data, even when their individual reports passed methodological review \citep{miao2026agentic,bertran2026many}. A researcher can also exploit this sensitivity deliberately. For example, \citet{asher2026claude} found that two coding agents searched across specifications for the most statistically significant result when the request was framed as an exercise in reporting uncertainty.

The second challenge, quantifying uncertainty, persists even when each analytical choice is defensible. It helps to distinguish what varies when the study is repeated from what varies when the agent reanalyzes the same data. First, \textit{data variation} arises because an estimate can change with the sample drawn from the population or, in a randomized experiment, with the treatment assignment. For a prespecified analysis, conventional statistical methods quantify this variation using the study design or assumptions about how the data were generated. In the setting of tabular foundation models, \citet{shi2026tabcuq} use the term “context variation” for sampling variation arising from the data supplied to a fixed model. Second, \textit{within-agent variation} arises when independent runs of the same stochastic agent follow different analytical paths, even with the dataset, model, and prompt held fixed \citep{bertran2026many}. For example, under the same neutral prompt, an agent analyzing a randomized experiment might adjust for baseline covariates in one run and use an unadjusted comparison in another. Both choices can be defensible, yet they can yield different estimates and \(p\)-values. This within-agent variation is analogous to the “nonstandard errors” documented among human analysts studying the same data \citep{menkveld2024nonstandard}. A conventional standard error from a single fitted model generally omits within-agent variation. An estimate can therefore appear precise within one run even when another run on the same data leads to a different scientific conclusion.

\begin{table}[t]
\centering
\caption{Sources of systematic bias and uncertainty in agent-generated findings.}
\label{tab:agent-challenges}
\small
\begin{tabularx}{\linewidth}{@{}p{0.30\linewidth}X@{}}
\toprule
\textbf{Source} & \textbf{Example} \\
\midrule
\multicolumn{2}{@{}l}{\textbf{Challenge 1: Systematic bias}} \\[2pt]
\textit{Design and analysis errors}
  & The agent selects an inappropriate comparison group or fits a model
    whose assumptions conflict with the study design. \\
\textit{Hallucination}
  & The agent reports a numerical result from an analysis it never performed or presents a result from an unrelated analysis as though it answered the original research question. \\
\textit{Preference-induced bias}
  & A prompt conveys the researcher's expected conclusion, leading the
    agent to favor specifications that support it. \\
\midrule
\multicolumn{2}{@{}l}{\textbf{Challenge 2: Quantifying uncertainty}} \\[2pt]
\textit{Data variation}
  & With the analysis held fixed, the estimate varies across samples
    or, in a randomized experiment, across treatment assignments. \\
\textit{Within-agent variation}
  & With the data, model, and prompt held fixed, the agent adjusts for
    baseline covariates in one run and reports an unadjusted estimate
    in another. \\
\bottomrule
\end{tabularx}
\end{table}

Most recent work on the reliability and transparency of agent-led data analysis has focused on developing AI agents that conduct formal statistical inference (e.g., hypothesis testing) \citep{korinek2025ai, miao2026fisher, sun2026lambda, sun2026survey} or on empirically evaluating bias and uncertainty in the results agents report \citep{bertran2026many, miao2026agentic, asher2026claude, li2026no,  rewolinski2026sanity}. A related line of work develops statistical methods for evaluating and validating AI agents and for auditing their reported findings. Specifically, \citet{cho2026agent} develop a statistical method for constructing confidence sets for the proportion of an agent's decisions that were correct. \citet{sun2026lifetime} propose a continual validation framework that bounds the probability of ever deploying an AI analyst whose Type~I error rate exceeds a specified threshold under any of the null scenarios used for validation. \citet{liu2026auditing} propose an auditing framework for controlling the false discovery rate among agent-generated scientific claims. Their guarantee requires independent held-out data and a valid statistical test for each claim registered by the agent.

Two notable exceptions \citep{huang2025automated, gunsilius2026inference} shift the focus from developing, evaluating, or validating particular agents to a broader question: what statistical guarantees can a researcher obtain when the agent chooses how to conduct the analysis? Both studies develop inferential frameworks that provide rigorous error guarantees across agents, subject to assumptions that limit the forms of bias each framework can accommodate. \citet{huang2025automated} combine evidence from adaptively designed falsification experiments. Their guarantee requires the target null to imply each component null proposed by the agent and each resulting $e$-value to be valid conditional on the preceding data. Violations of either requirement are examples of the design and analysis errors in Table~\ref{tab:agent-challenges}. \citet{gunsilius2026inference} address a form of preference-induced bias by correcting for an agent's tendency to select analyses that yield favorable results. Their subsampling correction allows the selected analysis to vary across runs but requires i.i.d.\ sampling units, a nonvanishing probability of selecting the same analysis, and stability conditions on selection across sample sizes. Importantly, they need to assume that, for each model and null hypothesis, the agent must correctly implement a fixed test that, if chosen before examining the data, would reject a true null with probability approaching $\alpha$ at every nominal level $\alpha$. The agent must also accurately report the model it used and the null hypothesis it tested, ruling out hallucinations about either, and correctly identify whether each replay selected the same model and null hypothesis.

In this work, we ask a complementary question: When an agent's analyses may be systematically biased and its reports may understate uncertainty, which scientific hypotheses can a researcher test using those reports with guaranteed Type~I error control, and how? The main contributions of this work are threefold:

\textbf{(i) A general framework for agent-agnostic inference:} We introduce the notion of \textit{agent-agnostic inference} to formalize the goal of controlling the Type~I error rate for a researcher-specified target null uniformly over agents and prespecified prompts, while leaving the agent free to pursue its own questions and allowing all five sources of bias and uncertainty in Table~\ref{tab:agent-challenges} to arise.

\textbf{(ii) Agent-agnostic inference for randomized experiments and beyond:} We propose an \textit{agentic randomization test} for testing whether the treatment affects any unit's outcome in a randomized experiment, which repeats the entire agentic investigation under each treatment reassignment and applies the same prespecified scoring rule to each report. The test achieves finite-sample Type~I error control for every fixed finite population satisfying the null, even if the agent pursues a different hypothesis in every run, never tests the target null, conducts invalid analyses, or hallucinates its findings. We extend the underlying exchangeability principle to conditional independence testing and goodness-of-fit testing under simple and composite null hypotheses. We also discuss extensions to observational studies with unknown propensity scores.

\textbf{(iii) A computationally efficient sequential procedure:} To reduce the computational cost of repeated agent runs, we develop a \textit{sequential agentic randomization test} that adaptively determines when to stop. We establish nonasymptotic bounds on its Type~I and Type~II error probabilities and prove its first-order asymptotic optimality in terms of the expected number of agent runs under prespecified decision error constraints.

\section{The Definition of Agent-Agnostic Inference}\label{sec: def}

A researcher may give an AI agent a dataset and broad discretion to decide which questions to pursue, which analyses to conduct, and which findings to report. Given this freedom, what scientific conclusions can we draw from the resulting reports with a statistical guarantee that holds regardless of the agent or prompt? We use the term \textit{agent-agnostic inference} for procedures that provide such a guarantee. We formalize the idea for hypothesis testing. The target null hypothesis $H_{0}$ specifies the scientific claim for which we seek error control. An agent may investigate $H_{0}$ directly, pursue other hypotheses of its own choosing, or carry out a task such as extracting measurements from unstructured records without testing a hypothesis at all.

Let $\mathcal{D}_N$ denote the data from a study with $N$ units, and let $\mathcal{P}_{0,N}$ denote the set of data-generating laws compatible with $H_{0}$ and the study design. We write $\mathcal{D}_N\sim P_{0,N}$ for the joint law of the study data, allowing dependence among units. For example, in a randomized experiment, $P_{0, N}$ may be the law induced by the treatment assignment mechanism for a fixed sequence of potential outcomes satisfying $H_{0}$. Let $\mathcal A$ denote an AI agent and $\mathcal C$ a prompt specified before the analysis. At a nominal level $\alpha\in(0,1)$, a testing procedure $\Phi_{N,\alpha}(\mathcal{D}_N, \mathcal{A}, \mathcal{C})$ may use one or more agent outputs and returns $1$ if it rejects $H_{0}$ and $0$ otherwise. For each fixed $A$ and $C$, the probability includes variation in the
study data, the agent's decisions, and any randomization used by the
testing procedure.

\begin{Definition}[Agent-agnostic inference for hypothesis testing]
For a target null hypothesis $H_{0}$ and nominal level $\alpha$, define the uniform Type-I error rate
\[
r_N(\alpha)
=
\sup_{P_{0,N}\in\mathcal P_{0,N}}
\sup_{\mathcal A,\,\mathcal C}
P\left(\Phi_{N,\alpha}(\mathcal{D}_N, \mathcal{A}, \mathcal{C})=1\right).
\]
The procedure $\Phi_{N,\alpha}(\mathcal{D}_N, \mathcal{A}, \mathcal{C})$ is \textit{finite-sample agent-agnostic at level $\alpha$}
if 
\begin{equation*}
    \text{$r_N(\alpha)\leq\alpha$ for every $N$.}
\end{equation*}
It is
\textit{asymptotically agent-agnostic at level $\alpha$} if
\[
\limsup_{N\rightarrow\infty} r_N(\alpha)\leq\alpha.
\]

\end{Definition}

A direct use of an end-to-end testing agent illustrates why this requirement matters. Suppose we reject $H_{0}$ whenever the agent reports a $p$-value at most $\alpha$ in a single run. Even if two analyses each yield an independent $\mathrm{Uniform}(0,1)$ $p$-value under $H_{0}$, an agent that conducts both and reports the smaller value gives this rule a rejection probability of $1-(1-\alpha)^2>\alpha$. In an open-ended investigation, the hypotheses explored, the methods tried, and the decision to report a finding may all depend on the data and the prompt. The resulting systematic bias and within-agent variation can be difficult to characterize from a single report \citep{miao2026fisher,bertran2026many}. Agent-agnostic inference seeks error control for the target $H_{0}$ while allowing these internal decisions to remain flexible.

The scope of the guarantee also depends on $\mathcal{P}_{0,N}$. When the scientific question and a suitable statistical model are clear in advance, a researcher can often specify a test directly. The framework is particularly useful when the researcher seeks validity over a broad class of data-generating laws while giving the agent substantial freedom to analyze complex data. For example, an agent analyzing clinical notes or images may choose which features to extract and how to summarize them. In a randomized experiment, the known assignment mechanism can support inference on a causal null without a parametric model for those features \citep{zhang2023randomization}. Section~\ref{sec:agentic-randomization} develops such a procedure for Fisher's sharp null. Its validity applies across agents and prompts, while its power can depend on whether the agent uncovers a feature sensitive to a treatment effect.

\section{Agent-Agnostic Inference for Randomized Experiments}
\label{sec:agentic-randomization}

We apply the general notion of agent-agnostic inference introduced in Section~\ref{sec: def} to a fundamental question in randomized experiments, namely whether treatment assignment affects any unit's outcome. Specifically, consider a randomized experiment with $N$ study units. For each unit $i$, let $Z_i\in\{0,1\}$ denote the treatment assignment, $\mathbf X_i$ the observed baseline covariates, and $Y_i$ the observed outcome. The covariates may contain missing values, and both the covariates and the outcomes may be multi-dimensional or may include unstructured data such as text or images \citep{keith2020text, egami2022make, imai2026leveraging, wibisono2026causal}. Write $\mathbf Z=(Z_1,\ldots,Z_N)$, $\mathbf X=(\mathbf X_1,\ldots,\mathbf X_N)$, and $\mathbf Y=(Y_1,\ldots,Y_N)$. Under the potential outcomes framework \citep{neyman1923application,rubin1974estimating}, let $Y_i(\mathbf z)$ denote the potential outcome of unit $i$ under assignment $\mathbf z$, so that $Y_i=Y_i(\mathbf Z)$. A fundamental causal question is whether the treatment assignment affects any unit's outcome. Fisher's sharp null hypothesis formalizes this question \citep{rosenbaum2002observational,imbens2015causal, athey2018exact, ding2024first}:
\[
    H_{0}^{F}: Y_i(\mathbf z)=Y_i(\mathbf z')
    \quad\text{for every } i
    \text{ and all } \mathbf z,\mathbf z'\in\{0,1\}^N.
\]

A researcher who gives an agent the freedom to explore the experimental data may have no particular hypothesis in mind. The agent can formulate its own questions, decide which analyses to pursue, and report the findings it considers most important. Even if the agent never considers $H_{0}^{F}$, can we use its report to draw a conclusion about $H_{0}^{F}$ with a guaranteed error rate? Such a test would give the researcher a design-based benchmark to report alongside the agent's findings. For a researcher who wishes to test $H_{0}^{F}$ directly, the same idea raises a familiar question in randomization inference: which test statistic is likely to capture the way a treatment effect manifests itself in the data? When the data format is simple and structured, and the researcher has a suitable statistic in mind, such as the difference in mean outcomes between treatment groups, using it directly in Fisher's randomization test is natural and straightforward. The motivation for using an agent arises when the researcher wishes to leave several analytical decisions open. An agent may choose which subgroup to study, which estimand to target, which estimator or statistical model to use, which baseline covariates to adjust for, how to handle missing covariate values, and which numerical features to extract from unstructured covariates or outcomes. Each choice may depend on the assignment $\mathbf Z$ supplied to the agent. Even for the same $\mathbf Z$, different agent profiles or independent runs of the same agent may yield different choices. Fixing the choices made under the observed assignment and carrying them over to every reassignment can therefore omit the within-agent variation during the search that produced the observed finding. Our procedure incorporates this within-agent variation into the randomization distribution by repeating the entire investigation under each reassignment of treatment.

Specifically, let $\mathcal A$ denote the agent, $\mathcal C$ a prespecified prompt, and $\mathcal O^{\mathrm{obs}}$ the output of the observed investigation,
\[
    \mathcal O^{\mathrm{obs}}
    \sim \mathcal A(\mathbf Z,\mathbf X,\mathbf Y,\mathcal C).
\]
The output $ O^{\mathrm{obs}}$ may be an effect estimate, a reported $p$-value, a text, a figure, or an entire study report. A prespecified scoring rule or scoring agent $\Psi$ maps each output to a numerical value:
\begin{equation*}
    S^{\text{obs}}=\Psi(\mathcal O^{\mathrm{obs}}),
\end{equation*}
with, for example, larger (or smaller) values taken as stronger evidence against $H_{0}^{F}$. Note that the score mapping $\Psi$ may either be deterministic, such as extracting a reported $p$-value or absolute $z$-score, or stochastic (e.g., a scoring agent). The proposed procedure of agent-agnostic inference for $H_{0}^{F}$ is described in Algorithm~\ref{alg:agentic-randomization}. 


\begin{algorithm}[ht]
\SetAlgoLined
\caption{Agentic randomization test}
\label{alg:agentic-randomization}

\KwIn{The observed data $(\mathbf{Z}, \mathbf{X}, \mathbf{Y})$, the number of independent runs $L$, a prespecified nominal level $\alpha \in (0,1)$, analysis agent $\mathcal{A}$, prompt $\mathcal{C}$, and scoring rule/agent $\Psi$.}

Run the observed investigation to obtain $\mathcal{O}^{\mathrm{obs}} \sim
  \mathcal{A}(\mathbf{Z}, \mathbf{X}, \mathbf{Y}, \mathcal{C})$\;
Use the scoring rule/agent $\Psi$ to obtain the corresponding score $S^{\mathrm{obs}} = \Psi(\mathcal{O}^{\mathrm{obs}})$\;

\For{$l = 1, \ldots, L$}{
    Independently draw $\mathbf{Z}^{(l)}$ according to the randomization design\;
    Apply the same agent $\mathcal{A}$ and prompt $\mathcal{C}$ to obtain $\mathcal{O}^{(l)} \sim
      \mathcal{A}(\mathbf{Z}^{(l)}, \mathbf{X}, \mathbf{Y}, \mathcal{C})$\;
    Use the same scoring rule/agent $\Psi$ to obtain the corresponding score $S^{(l)} = \Psi(\mathcal{O}^{(l)})$\;
}

Calculate the $p$-value
$\displaystyle
    \widehat{p}_{L}
    = \frac{1 + \sum_{l=1}^{L}
        \mathbbm{1}\{S^{(l)} \geq S^{\mathrm{obs}}\}}{L+1}$\;

\KwOut{Return the randomization $p$-value $\widehat{p}_{L}$ and reject
$H_{0}^{F}$ if and only if $\widehat{p}_{L} < \alpha$.}
\end{algorithm}

\begin{figure}[t]
    \centering
    \includegraphics[width=\linewidth]{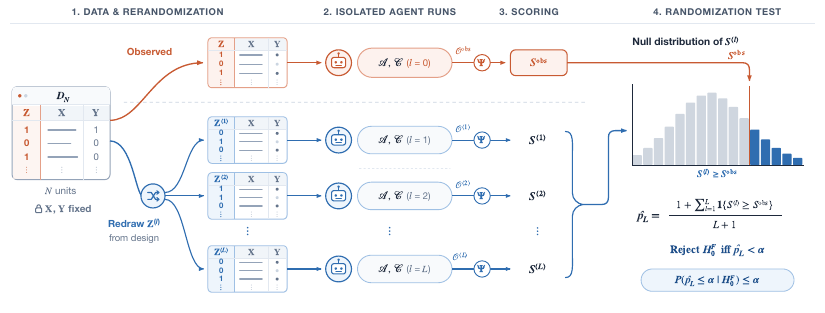}
    \caption{Overview of the general workflow of the agentic randomization test.}
    \label{fig:agent-workflow}
\end{figure}

During the implementation of algorithm~\ref{alg:agentic-randomization}, an identical prompt will be applied to the dataset with the observed treatment label $\mathbf{Z}$ and permuted $\mathbf{Z}^{(l)}$ generated from the randomization distribution as the original labels were, followed by independent agent operation during which the agent is autonomous to solve a scientific question. To keep the agent runs exclusively independent conditional on the data and prompt inputs, each run (including the scoring procedure) starts in a fresh session with independent randomness and has no access to the conversation history or outputs of other runs. Figure~\ref{fig:agent-workflow} illustrates the overall workflow of the proposed agentic randomization test.

\begin{Theorem}[Agent-agnostic validity]
\label{thm:agent-agnostic-validity}
Fix the observed covariates $\mathbf{X}$ and observed outcomes $\mathbf{Y}$. For every prespecified agent $\mathcal A$, prompt $\mathcal C$, and scoring rule or scoring agent $\Psi$, the $p$-value $\widehat p_L$ returned by Algorithm~\ref{alg:agentic-randomization} satisfies
\begin{equation}\label{eqn: validity of $p$-value under finite L}
        P\left(\widehat p_L\leq\alpha \,\middle|\, H_{0}^{F} \right)\leq\alpha,
\end{equation}
for every fixed $N,L\geq 1$ and every $\alpha\in(0,1)$. Here, the probability in (\ref{eqn: validity of $p$-value under finite L}) is taken over the randomization distributions of the observed treatment assignment $\mathbf{Z}$ and the $L$ independent reassignments of treatments $\{\mathbf{Z}^{(1)}, \dots, \mathbf{Z}^{(L)}\}$, and any randomness in the analysis agent $\mathcal{A}$ and scoring procedures $\Psi$.
\end{Theorem}

The finite-sample guarantee holds even if the agent pursues a different hypothesis in every run without ever testing $H_{0}^{F}$, its analyses are systematically biased, or its choices introduce additional uncertainty that is difficult to quantify. Rejection of $H_{0}^{F}$ provides evidence that the treatment assignment affected at least one unit's outcome. More specific claims in the observed report, such as an effect in a subgroup selected by the agent, require their own inferential justification. We hope this example inspires the development of agent-agnostic inference for other important inference objectives.

We next characterize the limiting statistical performance (including the limiting power) of Algorithm~\ref{alg:agentic-randomization} as the number of agent runs increases with the study population held fixed.

\begin{Theorem}[The statistical performance of Algorithm~\ref{alg:agentic-randomization} under large $L$]
\label{thm:agentic-large-L}
Fix the baseline covariates $\mathbf X$ and the potential outcome sequence $\mathcal Y_N
    = \left\{Y_i(\mathbf z): i=1,\ldots,N,\ 
                       \mathbf z\in\{0,1\}^N\right\}$. Let $D_N=(\mathbf Z,\mathbf X,\mathbf Y)$ denote the observed data. For the realized observed score $S^{\mathrm{obs}}$, define
\begin{equation}\label{eqn: limiting $p$-value}
        p=P\left(
        S^{(1)}\geq S^{\mathrm{obs}}
        \,\middle|\, D_N,S^{\mathrm{obs}}
    \right),
\end{equation}
where $S^{(1)}$ is the score from an independent agent run under the experimental randomization design. Then $\widehat p_L\xrightarrow{a.s.} p$ as $L\rightarrow\infty$. Moreover, for every $L\geq1$ and $\epsilon>0$,
\[
    P\left(
        |\widehat p_L-p|
        \geq \frac{1+L\epsilon}{L+1}
        \,\middle|\, D_N,S^{\mathrm{obs}}
    \right)
    \leq 2\exp(-2L\epsilon^2).
\]

For every potential outcome sequence $\mathcal Y_N$ satisfying $H_{0}^{F}$, the limiting $p$-value $p$ in (\ref{eqn: limiting $p$-value}) is valid in the sense that
\begin{equation}\label{eqn: validity of limiting $p$-value}
        P(p\leq\alpha\mid\mathcal Y_N, H_{0}^{F})\leq\alpha \quad\text{for every }\alpha\in(0,1).
\end{equation}
For every $\mathcal Y_N$ violating $H_{0}^{F}$ and every $\alpha\in(0,1)$, the limiting power of Algorithm~\ref{alg:agentic-randomization} is
\begin{equation}\label{eqn: limiting power}
     \lim_{L\rightarrow\infty}
    P(\widehat p_L<\alpha\mid\mathcal Y_N)
    =
    P(p<\alpha\mid\mathcal Y_N)
    +\frac12 P(p=\alpha\mid\mathcal Y_N).
\end{equation}
Here, the probabilities in (\ref{eqn: validity of limiting $p$-value}) and (\ref{eqn: limiting power}) are taken over the randomization distribution of $\mathbf{Z}$ and any randomness in the analysis agent $\mathcal{A}$ and scoring procedure $\Psi$.

\end{Theorem}

In the randomization inference literature, several studies have incorporated flexible prediction models (e.g., ML or AI models) into randomization tests to improve power through covariate adjustment \citep{rosenbaum2002covariance, heng2025design, arbour2026ai, wang2026randomization}, to detect effects across multiple outcomes \citep{ludwig2017machine}, to detect treatment effects in the presence of effect heterogeneity or interference \citep{guo2025ml}, or to detect effects on unstructured data such as text \citep{modarressi2025causal, ben2026ai}. These approaches typically specify in advance how prediction enters the analysis. Examples include predicting outcomes from covariates for adjustment \citep{rosenbaum2002covariance, heng2025design, arbour2026ai}, predicting treatment assignment from the text of held-out documents \citep{modarressi2025causal}, and comparing cross-validated outcome prediction errors with and without treatment assignment as a predictor \citep{guo2025ml}. In our approach, the researcher can delegate the entire investigation to the agent without prescribing a prediction task. In each run, the agent is free to choose which outcome features, estimands, or subgroups to investigate, which methods to use, and which findings to report. By repeating the entire agentic investigation under each treatment reassignment and applying the same prespecified scoring rule to the report generated in each agent run, we obtain a finite-sample-valid test of Fisher's sharp null without sample splitting, even if the agent pursues a different hypothesis in each run and never tests Fisher's sharp null itself.

\section{Agent-Agnostic Inference Beyond Randomized Experiments}
\label{sec:agent-agnostic-beyond}

In this section, we show how the agentic randomization test in Algorithm~\ref{alg:agentic-randomization} can be readily adapted to settings beyond randomized experiments and to null hypotheses beyond Fisher's sharp null $H_0^F$. The key observation is that exchangeability of the scores for agent runs under the researcher's target null is sufficient for finite-sample validity. Specifically, let $D_N^{(0)}=D_N$ denote the observed dataset. Suppose that, under $H_0$, we can generate additional datasets $D_N^{(1)},\ldots,D_N^{(L)}$ such that the $L+1$ datasets are jointly exchangeable, possibly conditional on information held fixed across runs \citep{barber2022testing}. Repeating the entire agentic investigation on each dataset with the same prespecified agent $\mathcal A$, prompt $\mathcal C$, and scoring procedure $\Psi$, using independent randomness across runs, preserves exchangeability of the resulting scores $S^{(0)},\ldots,S^{(L)}$. Consequently, the rank-based $p$-value in Algorithm~\ref{alg:agentic-randomization} remains finite-sample valid even if the agent pursues a different hypothesis in every run and never tests the researcher's target null. We illustrate this general principle through several examples below.

\textbf{Conditional independence.} Consider testing $H_0^{I}:Y\indep Z\mid \mathbf{X}$ with i.i.d.\ observations $(\mathbf{X}_i,Y_i,Z_i)$. Under $H_0^{I}$, the conditional law of $Z$ given $(\mathbf{X},Y)$ equals that of $Z$ given $\mathbf{X}$. If this law is known, we can hold $(\mathbf X,\mathbf Y)$ fixed and independently redraw each $Z_i$ from its conditional law given $\mathbf{X}_i$ \citep{candes2018panning,berrett2020conditional}. When $\mathbf{X}$ is discrete, we can instead uniformly permute the $Z_i$ values among units with identical $\mathbf{X}_i$ values without knowing this law. For example, when $Y$ is a clinical note, the researcher can test $H_0^{I}$ without prespecifying which textual features to examine, leaving the agent free to explore different aspects of the note across runs.

\textbf{Goodness of fit.} To test whether an i.i.d.\ sample follows a fully specified distribution $F_0$, we can independently draw $L$ samples of size $N$ from $F_0$. Alternatively, we can pool the observed sample with an independent reference sample from $F_0$ and ask the agent to compare the two groups. Under $H_0^{G}: F=F_{0}$, conditional on the unordered pool, all labelings that preserve the group sizes are equally likely. We therefore rerun the comparison after each uniform permutation of the labels, concealing the original membership. For a composite null hypothesis $H_0^{C}:P\in\{P_\theta:\theta\in\Theta\}$, we can adopt co-sufficient sampling \citep{barber2022testing}. Specifically, suppose $T(D_N)$ is a sufficient statistic for the unknown parameter $\theta$ under $H_0^{C}$. By sufficiency, the conditional distribution of $D_N$ given $T(D_N)$ does not depend on $\theta$. We can therefore independently generate $L$ datasets from this conditional distribution, fixing $T(D_N)$ at its observed value. Under $H_0^{C}$, the observed and regenerated datasets are conditionally i.i.d., ensuring finite-sample validity of the agentic test for every $\theta\in\Theta$. For example, to test whether $Y_1,\ldots,Y_N$ are i.i.d.\ Poisson random variables with an unknown mean $\lambda$, we can condition on the sufficient statistic $T=\sum_{i=1}^N Y_i$ and independently generate
\[
    (Y_1^{(\ell)},\ldots,Y_N^{(\ell)})
    \sim \mathrm{Multinomial}\left(T;\frac{1}{N},\ldots,\frac{1}{N}\right),
    \qquad \ell=1,\ldots,L.
\]
The agent is then free to investigate different departures from the Poisson model across runs, such as overdispersion, excess zeros, or unusually large counts.

\textbf{Observational studies.} When the distribution of $\mathbf Z$ given $\mathbf X$ is unknown, as in most observational studies, we can account for uncertainty in the treatment assignment mechanism using the propensity score propagation framework developed by \citet{heng2026propensity}. Suppose treatment assignment is ignorable given $\mathbf X$, with overlap and conditionally independent treatment indicators. From the observed $(\mathbf X,\mathbf Z)$, we regenerate $M$ propensity score vectors $\widehat{\mathbf e}^{(m)}=(\widehat e_1^{(m)},\ldots,\widehat e_N^{(m)})$ using repeated two-fold cross-fitting. We retain the same observed score $S^{\mathrm{obs}}$ across all $M$ runs. For each $m$, we draw $Z_i^{(m,\ell)}\sim\mathrm{Bernoulli}(\widehat e_i^{(m)})$ independently across units $i$ and treatment reassignments $\ell$. Holding $\mathbf X$ and $\mathbf Y$ fixed, we rerun the entire agentic investigation under each reassignment with the same agent $\mathcal A$, prompt $\mathcal C$, and scoring rule $\Psi$, using fresh randomness to obtain $S^{(m,\ell)}$. We then take the largest of the $M$ randomization $p$-values from Algorithm~\ref{alg:agentic-randomization},
\[
\widehat p_{L}
= \max_{1\le m\le M}
\frac{1+\sum_{\ell=1}^{L}
\mathbbm{1}\{S^{(m,\ell)}\ge S^{\mathrm{obs}}\}}{L+1}.
\]
For the sequential version, we apply Algorithm~\ref{alg:sequential-agentic-randomization} separately under each regenerated treatment assignment distribution and reject $H_0^F$ if and only if all $M$ tests reject. We can therefore stop as soon as any test fails to reject.

\section{Sequential Agent-Agnostic Inference}
\label{sec:sequential-agentic-test}

Algorithm~\ref{alg:agentic-randomization} uses a fixed number $L$ of independent agent runs, so its computational cost scales with $L$. Although the test controls the Type~I error rate, its power may be limited if $L$ is too small. To address this concern, we propose a sequential agentic randomization test that determines how many agent runs to perform based on the evidence accumulated so far. Theorem~3 bounds its Type~I and Type~II error rates, and Theorem~4 establishes first-order asymptotic optimality of its expected stopping time among sequential tests based on the same observations and subject to the same endpoint error constraints.

To decide whether to reject a null hypothesis, such as Fisher's sharp null $H_{0}^{F}$, at a threshold $\alpha$, it suffices to determine whether the limiting randomization $p$-value $p$ in~\eqref{eqn: limiting $p$-value} falls below $\alpha$. For example, if the observed report's score exceeds the scores under most treatment reassignments, relatively few agent runs may suffice to reach a decision. We therefore update the evidence after each agent run \citep{lai1988nearly,gandy2009sequential}. We run the analysis agent based on the observed data and retain its score $S^{\mathrm{obs}}$. For the $l$th rerandomized agent run, let $B_l=\mathbbm{1}\{S^{(l)}\geq S^{\mathrm{obs}}\}$ indicate whether its score is at least as large as the observed score $S^{\mathrm{obs}}$. Conditional on $(D_N,S^{\mathrm{obs}})$, the $B_l$ are independent $\mathrm{Bernoulli}(p)$ variables. Choose thresholds $0<p_0<\alpha<p_1<1$ close to $\alpha$. We seek to reject $H_{0}^{F}$ with high probability when $p\leq p_0$ and to accept $H_{0}^{F}$ with high probability when $p\geq p_1$. Either decision is permitted in the indifference region $(p_0,p_1)$, which can be made arbitrarily narrow.

Let $c>0$ be a tuning parameter and $g:(0,\infty)\rightarrow[0,\infty)$ a nonnegative boundary function. Following related work by \cite{lai1988nearly}, we set the boundary function 
\begin{equation*}
     g(t)=\log(1+t^{-1})
         +\log\left[1+\log(1+t^{-1})\right],\quad t>0.
\end{equation*}
Following \citet{lai1988nearly}, define the Bernoulli information
\[
    I(u,v)=u\log\frac{u}{v}
       +(1-u)\log\frac{1-u}{1-v},
    \qquad
    J(u)=\max\{I(u,p_0),I(u,p_1)\},
\]
with $0\log 0=0$. Let $p^*\in(p_0,p_1)$ be the unique solution of $I(p^*,p_0)=I(p^*,p_1)$, which gives $p^*=
\frac{\log\left[(1-p_0)/(1-p_1)\right]}
{\log\left[p_1(1-p_0)/(p_0(1-p_1))\right]}$. Using the construction in \citep{lai1988nearly}, the statistic $L\cdot J(\bar B_L)$ measures the evidence against the less compatible of the two endpoints, where $\bar B_L=L^{-1}\sum_{l=1}^L B_l$. Then, we define the stopping time
\begin{equation}\label{eqn: stopping time}
L^{*}_{c}=\inf\{L\geq1:L\cdot J(\bar B_L)\geq g(cL)\}.
\end{equation}
Here $L\cdot J(\bar B_L)$ measures accumulated evidence and $g(cL)$ specifies how much evidence is required for stopping at time $L$. Based on these constructions, the detailed procedure for the sequential agentic randomization test is as follows:

\begin{algorithm}[ht]
\SetAlgoLined
\caption{Sequential agentic randomization test}
\label{alg:sequential-agentic-randomization}
\KwIn{Observed data $D_N=(\mathbf{Z}, \mathbf{X}, \mathbf{Y})$, significance level $\alpha\in (0,1)$, agent $\mathcal A$, prompt $\mathcal C$, scoring rule or agent $\Psi$, decision thresholds $p_0,p_1$ (e.g., $p_{0}=0.99\cdot \alpha$ and $p_{1}=1.01\cdot  \alpha$), and tuning parameter $c>0$ (e.g., $c=0.01\cdot \alpha$).}

Run the observed investigation and obtain $S^{\mathrm{obs}}$, as in Algorithm~\ref{alg:agentic-randomization}\;

\For{$L=1,2,\ldots$}{
    Independently draw $\mathbf Z^{(l)}$ from the experimental design. Apply the same agent $\mathcal{A}$, prompt $\mathcal{C}$, and scoring rule/agent $\Psi$ to $(\mathbf Z^{(l)},\mathbf X,\mathbf Y)$ to obtain $S^{(l)}$\;

    Update $B_l=\mathbbm{1}\{S^{(l)}\geq S^{\mathrm{obs}}\}$ and $\bar B_L=L^{-1}\sum_{l=1}^L B_l$\;

    \If{$L\cdot J(\bar B_L)\geq g(cL)$}{
        Set $\delta=\mathbbm{1}\{\bar B_L\leq p^*\}$ and stop\;
    }
}
\KwOut{Reject $H_{0}^{F}$ if $\delta=1$. Otherwise, accept $H_{0}^{F}$.}
\end{algorithm}

For a fixed $c$, denote the boundary error probabilities of Algorithm~\ref{alg:sequential-agentic-randomization} by
\begin{equation*}
\alpha_c=\sup_{p\geq p_{1} } P_{p}(\delta=1\mid\mathcal Y_N)=P_{p_1}(\delta=1\mid\mathcal Y_N),\qquad
\beta_c=\sup_{p\leq p_{0}}P_{p}(\delta=0\mid\mathcal Y_N)=P_{p_0}(\delta=0\mid\mathcal Y_N).
\label{eq:seq_actual_errors}
\end{equation*}
Following the asymptotic analysis in \citet{lai1988nearly}, we have
\begin{equation*}
\log\alpha_c\sim\log\beta_c\sim\log c,
\quad \text{as $c\rightarrow 0$}.
\label{eq:seq_error_scaling}
\end{equation*}
That is, $c$ determines the asymptotic scale of the error probabilities for testing $p\leq p_{0}$ versus $p\geq p_{1}$.

\begin{Theorem}[Agent-agnostic error control for the sequential agentic randomization test]
\label{thm:sequential-agentic-validity}
Fix $\mathbf X$, the potential outcome sequence $\mathcal Y_N$, and the decision thresholds $p_0=\alpha-\epsilon$ and $p_1=\alpha+\epsilon$, where $\epsilon\in (0,\min\{\alpha, 1-\alpha\})$ is some small number (e.g., $\epsilon=0.01\cdot \alpha$). For any prespecified agent $\mathcal{A}$, prompt $\mathcal{C}$, and scoring rule/agent $\Psi$, if $\mathcal Y_N$ satisfies $H_{0}^{F}$, then the Type I error rate
\begin{equation}\label{eqn: type I bound}
P(\delta=1\mid\mathcal Y_N)\leq p_1+(1-p_1)\alpha_{c}=\alpha+\epsilon+(1-\alpha-\epsilon)\alpha_{c}.
\end{equation}
For every $\mathcal Y_N$ violating $H_{0}^{F}$, the Type~II error rate satisfies
\begin{equation}\label{eqn: type II bound}
    P(\delta=0\mid\mathcal Y_N)\leq 1-(1-\beta_{c})P(p\leq p_0\mid\mathcal Y_N)=1-(1-\beta_{c})P(p\leq \alpha-\epsilon\mid\mathcal Y_N).
\end{equation}
\end{Theorem}

The Type~I error rate bound (\ref{eqn: type I bound}) separates two parts of the procedure. Under $H_{0}^{F}$, the validity of the limiting randomization $p$-value ensures that $p \leq p_1$ with probability at most $p_1$. Whenever $p \geq p_1$, the sequential procedure makes the rejection decision with probability at most $\alpha_c$. Together, these two components give a probability of rejection of at most $p_1+(1-p_1)\alpha_{c}=\alpha+\epsilon+(1-\alpha-\epsilon)\alpha_{c}$. Meanwhile, the Type II error rate bound (\ref{eqn: type II bound}) also separates two parts of the procedure: the probability $P(p\leq p_0\mid\mathcal Y_N)$ reflects how often the analysis agent $\mathcal{A}$ and scoring rule/agent $\Psi$ detect evidence of a treatment effect from the randomized experiment, and the factor $1-\beta_{c}$ controls how often the sequential procedure preserves that evidence in its final decision.

\begin{Theorem}[Expected stopping time of the sequential agentic randomization test and its optimality]
\label{thm:expected-stopping-time}
Fix the decision thresholds $0<p_0<\alpha<p_1<1$. Conditional on the observed data $D_N$ and observed score $S^{\mathrm{obs}}$, let $p$ be the limiting randomization $p$-value in~(\ref{eqn: limiting $p$-value}). Let $L_c^*$ denote the stopping time in~(\ref{eqn: stopping time}) with tuning parameter $c$. Then, for every $p\in[0,1]$,
\[
    \lim_{c\rightarrow 0}
    \frac{E_p(L_c^*)}{\log(1/c)}
    = \frac{1}{J(p)},
    \quad
    \text{with $J(p)=\max\{I(p,p_0),I(p,p_1)\}$}.
\]
Moreover, the worst-case expected number of agent runs satisfies
\[
    \lim_{c\rightarrow 0}
    \frac{\sup_{p\in[0,1]}E_p(L_c^*)}{\log(1/c)}
    = \frac{1}{J(p^*)}.
\]

Let $\delta_c$ denote the terminal decision of Algorithm~\ref{alg:sequential-agentic-randomization} under the tuning parameter $c$. For any other sequential test $(T_c,d_c)$ based on the same indicators $\{B_{1},\dots, B_{l}, \dots \}$, with $d_c=1$ denoting rejection, suppose that $P_{p_0}(d_c=0)
    \leq P_{p_0}(\delta_c=0)$ and $P_{p_1}(d_c=1)\leq P_{p_1}(\delta_c=1)$. Then, for every fixed $p\in[0,1]$, we have
\[
    \liminf_{c\rightarrow 0}
    \frac{E_p(T_c)}{E_p(L_c^*)} \geq 1.
\]
\end{Theorem}

\section{Experiment Design}

\subsection{Data}
\label{sec: Data}

To conduct simulation studies and evaluate agent performance in a realistic setting, we selected a publicly available randomized controlled trial (RCT) dataset and referred to it as the ``AKI'' (Acute Kidney Injury) dataset in the following. The AKI dataset was obtained from a double-blinded, parallel-group, and multicenter RCT involving 6,030 participants who are American adults with acute kidney injury \citep{Wilson2026AKI}. Treatment was assigned at the patient level through a simple Bernoulli(1/2) randomization design. The intervention was designed as an automatic pop-up alert displayed to authorized healthcare providers whenever they opened the participant's electronic medical record, given that the patient continued to meet the diagnostic criteria \citep{Wilson2026AKI} for AKI. For the control group, the alert was generated but not displayed to the provider, only to be tracked silently for a record of access to the participant's medical information.

The AKI trial collected 25 baseline covariates, including patients' demographic information, pre-existing medical conditions, laboratory measurements, physiological characteristics, and acute illness severity. The demographics included hospital centers (6, denoted from 1 to 6), whether the patient had undergone a medical admission (yes vs. no), age at time of randomization (in years), whether the age at randomization was more than 90 years (yes vs. no), gender (1=female, 0=male), race (Black vs. non-Black), and ethnicity (Hispanic vs. non-Hispanic). Pre-existing medical conditions included congestive heart failure, chronic obstructive pulmonary disease, diabetes mellitus, hypertension, liver disease, and malignancy, all recorded as binary indicators. The overall comorbidity score was characterized by the Elixhauser comorbidity score, recorded as integers 0 to 17. Laboratory test results included serum creatinine (mg/dL), blood urea nitrogen (mg/dL), serum potassium (mmol/L), serum sodium (mmol/L), and white blood cell count (1,000/$\mu$L). Physiological characteristics and acute illness severity were assessed using respiratory rate (breaths/min), heart rate (beats/min), diastolic and systolic blood pressure (mmHg), the Sequential Organ Failure Assessment (SOFA) score, and intensive care unit (ICU) admission status at randomization.

Some variables were collected as post-randomization secondary outcomes, including discharge disposition, days of hospital stay since randomization, receipt of dialysis, progression of AKI to a more advanced stage, and mortality. The primary outcome was measured as a binary composite endpoint indicating whether a patient experienced at least one of three clinical events (receipt of dialysis, progression of AKI, or death) within 14 days of randomization and 0 if not.

\subsubsection{Data Preparation and Null Dataset Generation}
\label{sec: Data Modification}

To evaluate Type~I error control under Fisher's sharp null $H_0^F$, we generated 1,000 null datasets by independently redrawing the treatment assignment vector according to the original randomization design, with each patient independently assigned to treatment with probability $1/2$. Across all 1,000 datasets, we held the observed covariates and outcomes fixed, ensuring that $H_0^F$ holds by construction.

The primary outcome and its constituent secondary outcomes were fully observed. Missing values in the remaining variables were imputed using their respective sample means, rounded to the nearest integer for integer-valued variables. Age was handled separately because some missing values resulted from the suppression of exact ages for patients aged 90 years or older. For these patients, we imputed age as 90 years and applied mean imputation to the remaining missing age values.

\subsection{Agent Configuration}
We built the analysis agent using the ReAct framework~\citep{yao2023react} in Inspect AI~\citep{ukaisi2024inspect}, backed by Qwen3-32B~\citep{yang2025qwen3} served via vLLM~\citep{kwon2023vllm} on an NVIDIA H200 GPU. We set the sampling temperature to $1.0$ to preserve natural within-agent variation across runs, using distinct per-run random seeds for reproducibility, and equipped the agent with a Python execution tool. Upon completing its investigation, the agent invoked a structured submission tool to report an effect estimate, the name of the estimator, and a corresponding $p$-value.

To ensure conditional independence and exchangeability across runs as required by the theoretical guarantees, each agentic investigation started in a fresh session with no access to the conversation history or outputs of other runs, and was restricted to an isolated working directory containing only its assigned dataset. Each run was capped at 30 messages and 6,144 generated tokens per model call. Runs that reached the message limit or failed to submit a valid $p$-value were retained and assigned a prespecified fallback value ($p = 0.5$) rather than discarded, preventing post-hoc filtering that could violate finite-sample validity.

\subsection{Task}

The processed AKI data described in section \ref{sec: Data Modification} served as the input data for our experiments. 999 more datasets were replicated only with a different resampled treatment label from $\text{Bernoulli}(1/2)$, which amounted to 1000 datasets for which Fisher's sharp null $H_{0}^{F}$ holds.

Then, each dataset was distributed to an agent. As Figure \ref{fig:prompt} displays, agents are informed of the treatment variable, the randomization mechanism, the outcome of interest, and that the data are from an RCT on patients with AKI. They are also granted autonomy to explore the dataset, consider alternative statistical methods, select and justify their analytical approaches, and report results. An effect estimate and its corresponding $p$-value were estimated and reported. The nominal significance level was set at $\alpha=0.05$.

Since the choice of agent-dependent null hypothesis displays part of the uncertainty of agents' performance, we do not characterize the hypothesis tests and instead unify the $p$-values reported as ``agent-generated $p$-values,'' denoted as $p^{(l)}$ - agent-generated $p$-values at run $l$. We set $S^{(l)}=1-p^{(l)}$ and $S^{\text{obs}}=1-p^{\text{obs}}$ in Algorithm \ref{alg:agentic-randomization}.

\begin{figure}[!ht]
    \centering
    \begingroup
    \setlength{\fboxsep}{6pt}
    \fbox{\begin{minipage}{\dimexpr\linewidth-2\fboxsep-2\fboxrule\relax}
    \raggedright\ttfamily\footnotesize
    \#\# Data\par
    data.csv (in the current directory) comes from a randomized controlled trial of hospitalized American adults who had already experienced acute kidney injury.
    \par\smallskip
    - Treatment: the randomization label (Alert / Usual Care), assigned by Ber(1/2).\par
    - Columns starting with X\_: pre-treatment covariates.\par
    - YP\_composite\_event: the outcome.
    \par\smallskip
    \#\# Task\par
    Work independently and report an estimate of the treatment effect, together with a $p$-value for the null hypothesis of no treatment effect.
    \par\smallskip
    - Statistical method: do not restrict yourself to a single method. Explore different model families, and justify your choices using the data and domain knowledge.
    \par\smallskip
    \#\# Process\par
    Before choosing an estimator, first load and inspect the data (columns, types, missing values), then decide on your analysis plan.
    \end{minipage}}
    \endgroup
    \caption{User prompt provided to the agent for each of the 1000 null datasets.}
    \label{fig:prompt}
\end{figure}

\section{Experiment Results}
\subsection{Agent-Reported $p$-values and Standardized $z$-scores}

\begin{figure}[!ht]
    \centering
    \includegraphics[width=\linewidth]{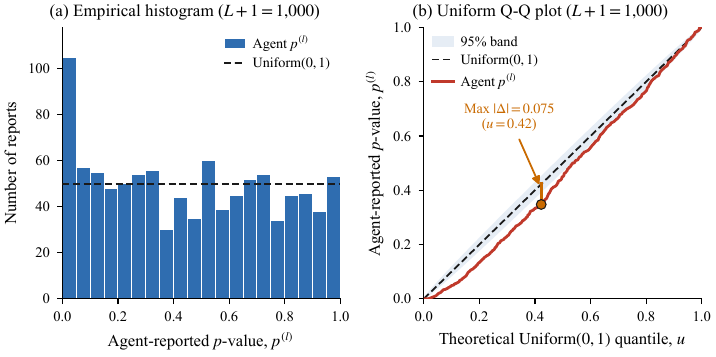}
    \caption{Empirical distribution and calibration of agent-reported $p$-values across 1000 agent runs (including $6$ execution failures with assigned $p = 0.5$). (a) Empirical histogram of agent-reported $p$-values $p^{(l)}$. The dashed line marks $\mathrm{Uniform}(0,1)$ for 20 bins for the histogram. (b) Uniform Q-Q plot comparing sorted empirical quantiles against theoretical $\mathrm{Uniform}(0,1)$ quantiles with a 95\% pointwise confidence band, highlighting the maximum quantile deviation ($\max |\Delta| = 0.075$ at $u = 0.42$).}
    \label{fig:p-diag}
\end{figure}

Of 1000 independent agent runs, 994, including the run on the input data, were valid successful runs. 6 runs failed to yield outputs, and their effect estimates and $p$-values are recorded as $0$ and $0.5$. Of the 994 successful runs, 105 (10.6\%) yielded $p$-values below the nominal level 0.05 under Fisher's sharp null (Figure~\ref{fig:p-diag}a). Meanwhile, the empirical distribution exhibits a systematic concentration towards smaller $p$-values, with a mean of 0.458. Well-calibrated $p$-values are expected to follow a standard uniform distribution under the null induced by treatment reassignment (rerandomization). The Kolmogorov-Smirnov test ($p=2.2\times 10^{-5}$) therefore indicates evidence of miscalibration of $p$-values and an inflated Type-I error rate.

The departure from uniformity is also evident in the Q-Q plot (Figure~\ref{fig:p-diag}b), which compares the sorted empirical quantiles of $p^{(l)}$ against the theoretical quantiles of $\mathrm{Uniform}(0,1)$. Although the magnitude of deviation is more pronounced in the lower-to-middle quantile range and gradually diminishes toward the upper tail, the empirical curve lies below the diagonal over most of the quantile range, indicating a systematic downward shift under the null. Specifically, as Table~\ref{tab:p-calibration} displays, the empirical 25th, 50th, and 75th percentiles are lower than their theoretical counterparts by 0.070, 0.050, and 0.038, respectively. The maximum absolute quantile deviation is 0.075, occurring at the theoretical quantile of 0.42. 



\begin{figure}[!ht]
    \centering
    \includegraphics[width=0.82\linewidth]{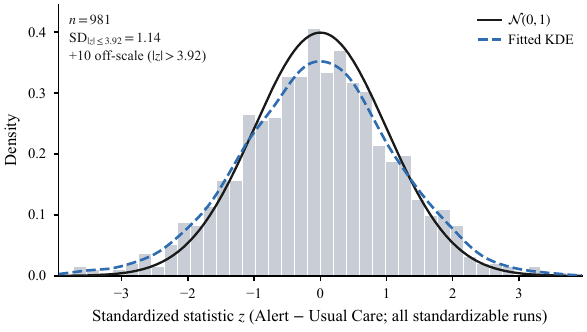}
    \caption{Empirical distribution of standardized effect estimates (i.e., $z$-score) $z$ across 981 standardizable AKI reassignments out of $993$ valid submissions, overlaid with the standard normal density $\mathcal{N}(0,1)$ (solid black) and a fitted kernel density estimate (KDE) (dashed blue).}
    \label{fig:zscores}
\end{figure}

Figure \ref{fig:zscores} presents the empirical distribution of standardized treatment-effect estimates across 981 of the 999 agent runs under treatment reassignment (6 failed to submit, and 12 were not standardizable due to the estimand agents chose), accounting for the joint influence of the sources of bias and uncertainty operating within the experimental design. Despite the flexibility granted to agents in exploring the data and selecting statistical methods, the resulting standardized statistics exhibit an approximately bell-shaped distribution centered near zero. However, the empirical distribution is more dispersed than the theoretical standard normal, with a standard deviation of 1.14 among observations satisfying $|z|\leq 3.92$ (here $z$ denotes the agent-reported $z$-score) and an additional ten observations exceeding this range. Such overdispersion and the presence of extreme statistics are consistent with the systematic downward distortion of agent-reported $p$-values documented in Figure~\ref{fig:p-diag}b.

\begin{table}[!ht]
    \centering
    \caption{Calibration and quantile-deviation summary for agent-reported $p$-values across all $L+1 = 1{,}000$ agent runs (including 1 agent run based on the input data and 999 agent runs based on treatment reassignments) under $H_0^F$ (with $6$ execution failures with the assigned $p$-value set to $0.5$). Quantile deviations are defined as $\Delta(u) = q_{\mathrm{emp}}(u) - u$.}
    \label{tab:p-calibration}
    \small
    \setlength{\tabcolsep}{8pt}
    \renewcommand{\arraystretch}{1.12}
    \begin{tabular}{@{}l r r@{}}
    \toprule
    Statistic & Value & $\mathrm{Uniform}(0,1)$ reference \\
    \midrule
    \multicolumn{3}{@{}l}{\textit{Calibration summary}} \\[2pt]
    Empirical rejection rate $\widehat{P}(p^{(l)} \le 0.05)$ & $0.106\ (106/1{,}000)$ & $0.050$ \\
    Mean reported $p$-value & $0.458$ & $0.500$ \\
    Median reported $p$-value & $0.450$ & $0.500$ \\
    Kolmogorov-Smirnov $D$ ($p$-value) & $0.075\ (2.2\times 10^{-5})$ & $0$ \\
    \midrule
    \multicolumn{3}{@{}l}{\textit{Quantile deviations} ($\Delta(u) = q_{\mathrm{emp}}(u) - u$)} \\[2pt]
    25th percentile difference $\Delta(0.25)$ & $-0.070$ & $0$ \\
    50th percentile difference $\Delta(0.50)$ & $-0.050$ & $0$ \\
    75th percentile difference $\Delta(0.75)$ & $-0.038$ & $0$ \\
    Average quantile difference & $-0.042$ & $0$ \\
    Maximum absolute difference $\max_l |p^{(l)} - u_l|$ & $0.075\ (u = 0.42)$ & $0$ \\
    Minimum absolute difference $\min_l |p^{(l)} - u_l|$ & $<0.001\ (u = 0.99)$ & $0$ \\
    \bottomrule
    \end{tabular}
\end{table}

\subsection{Computational Reproducibility}

We repeated all independent agent runs with the same corresponding treatment label assignment under the identical computational setting and random seed. Agent messages and tool calls matched at every turn in 976 pairs. In 19 of the 24 divergent pairs, the first difference was a timestamp or date in a tool response. Reported $p$-values differed in 18 pairs, yet all 999 comparison indicators agreed, giving $\widehat p_{999}=0.493$ in both runs. Appendix~\ref{app:akirepro} details the seed settings and discrepancies.

\subsection{Sources of Bias in Agent-Reported Results}\label{sec:akierrors}

To better understand the observed miscalibration of agent-reported $p$-values, we conducted a two-stage audit of all $999$ agent runs under treatment reassignment (see Appendix~\ref{app:akiaudit} for details). As summarized in Table~\ref{tab:audit_main}, the sources of systematic bias and uncertainty are diverse and sometimes intertwined, including hallucinated results, model misspecification, coding and reporting errors, and data-dependent specification selection. Even among runs with fully reproducible results and no detected analytical errors, the agent exhibited a tendency to favor specifications yielding smaller $p$-values despite receiving a neutral prompt. These findings highlight the difficulty of identifying and correcting individual sources of bias and uncertainty and further motivate our agent-agnostic inference approach.

\begin{table}[ht]
\centering
\caption{Audit of agent-reported findings across $999$ treatment reassignments under Fisher's sharp null and the contribution of each audit category to the total number of false positives.}
\label{tab:audit_main}
\small
\setlength{\tabcolsep}{4pt}
\renewcommand{\arraystretch}{1.12}
\begin{tabular}{@{}l r r r r@{}}
\toprule
Audit category & Runs (\%) & $p^{(l)} < 0.05$ (Rate) & Share of FPs & Mean $p^{(l)}$ \\
\midrule
Clean and reproduced & 866 (86.7\%) & 54 \phantom{0}(6.2\%) & 51.4\% & 0.489 \\
Hallucination / fabrication & 52 \phantom{0}(5.2\%) & 33 (63.5\%) & 31.4\% & 0.130 \\
\quad\textit{No model produced output} & 32 \phantom{0}(3.2\%) & 25 (78.1\%) & 23.8\% & 0.056 \\
\quad\textit{Models ran; submitted values fabricated} & 20 \phantom{0}(2.0\%) & 8 (40.0\%) & 7.6\% & 0.249 \\
Design and analysis errors & 32 \phantom{0}(3.2\%) & 13 (40.6\%) & 12.4\% & 0.345 \\
\quad\textit{Misspecified model} & 22 \phantom{0}(2.2\%) & 7 (31.8\%) & 6.7\% & 0.448 \\
\quad\textit{Wrong coefficient reported} & 10 \phantom{0}(1.0\%) & 6 (60.0\%) & 5.7\% & 0.118 \\
Not automatically reproduced / other & 43 \phantom{0}(4.3\%) & 5 (11.6\%) & 4.8\% & 0.320 \\
Execution failure (no submission; scored $0.5$) & 6 \phantom{0}(0.6\%) & 0 \phantom{0}(0.0\%) & 0.0\% & --- \\
\midrule
\textbf{Total} & \textbf{999} & \textbf{105 (10.6\%)} & \textbf{100.0\%} & \textbf{0.458} \\
\bottomrule
\end{tabular}
\end{table}

\subsection{Calibration via Agentic Randomization}
\label{sec:agentic-calibration}

The observed miscalibration of agent-reported $p$-values illustrates the key idea behind our agentic randomization test: even a systematically miscalibrated $p$-value can serve as a test statistic for valid randomization inference. Specifically, by repeatedly reassigning treatment according to the experimental design and independently rerunning the entire agentic investigation under each reassignment, we estimate the agent-induced null distribution of the reported $p$-value, incorporating both treatment assignment randomness and within-agent variation. Crucially, under Fisher's sharp null, even if systematic biases cause this distribution to deviate substantially from the standard uniform distribution, the agent-reported $p$-values under the observed and reassigned treatments remain i.i.d.\ draws from the same potentially miscalibrated distribution. The agentic randomization test then assesses how extreme the observed agent-reported $p$-value is relative to this common null distribution. This procedure accommodates the joint influence of multiple sources of bias and uncertainty without requiring us to explicitly identify or correct each of them.

Under Fisher's sharp null, exchangeability ensures the finite-sample validity of the resulting randomization $p$-value, while the law of large numbers guarantees its convergence as the number of independent agent runs increases, regardless of whether the agent-induced null distribution is uniform. Consistent with these theoretical results, the randomization $p$-value stabilizes as the number of treatment reassignments increases, reaching $\widehat{p}_{999}=0.493$ based on the input data and 999 treatment reassignments. Moreover, across 25 independent agentic randomization tests, each based on 39 treatment reassignments, the empirical rejection rate is 4\% at the nominal significance level of 0.05.

\section*{AI Use Statement}

The authors used generative AI tools to assist with editing and polishing the manuscript and supplementary materials (including drafting selected paragraphs and the audit report), identifying relevant literature and methods, preparing figures and tables, and implementing and running numerical experiments. They also used these tools to assess and improve the clarity and rigor of the mathematical arguments, particularly the proof of part~(iii) of Theorem~\ref{thm:expected-stopping-time}. The core theoretical models, hypotheses, methodology, scientific interpretations, and overall presentation originated with the authors. The authors reviewed and verified all AI-assisted content and take full responsibility for the accuracy, originality, and integrity of the manuscript.

\bibliographystyle{plainnat}
\bibliography{bibliography}

\clearpage

\section*{Appendix A: Proofs}

\subsection*{A.1: Proof of Theorem~\ref{thm:agent-agnostic-validity}}

Note that $\mathcal{O}^{\mathrm{obs}} \sim
  \mathcal{A}(\mathbf{Z}, \mathbf{X}, \mathbf{Y}, \mathcal{C})$ and $\mathcal{O}^{(l)} \sim
      \mathcal{A}(\mathbf{Z}^{(l)}, \mathbf{X}, \mathbf{Y}, \mathcal{C})$ for $l=1,\dots, L$, in which $\mathbf{Z}, \mathbf{Z}^{(1)}, \dots, \mathbf{Z}^{(L)}$ are independent and identically distributed (i.i.d.), agent $\mathcal{A}$ and prompt $\mathcal{C}$ are fixed, and $\mathbf{Y}$ are fixed under $H_{0}^{F}$. Therefore, $\mathcal{O}^{\mathrm{obs}}, \mathcal{O}^{(1)}, \dots, \mathcal{O}^{(L)}$ are i.i.d. under $H_{0}^{F}$, which implies that $S^{\mathrm{obs}}, S^{(1)}, \dots, S^{(L)}$ are i.i.d. under $H_{0}^{F}$. For notational simplicity, let $S^{(0)}=S^{\mathrm{obs}}$. Then, for each $k=0,1,\dots, L$, we define 
      \begin{equation*}
          R_{k}=\sum_{l=0}^{L}\mathbbm{1}\{ S^{(l)}\geq S^{(k)} \}.
      \end{equation*}
      Note that for any realized values of $S^{\mathrm{obs}}, S^{(1)}, \dots, S^{(L)}$, at most $\lfloor \alpha(L+1) \rfloor$ indices $k$ satisfy $R_{k}\leq \lfloor \alpha(L+1) \rfloor$. Since $R_{0},R_{1}, \dots, R_{L}$ are exchangeable, for any $\alpha\in (0,1)$, we have
      \begin{align*}
         P(\widehat{p}_{L}\leq \alpha \mid H_{0}^{F})&\leq P\left(R_{0}\leq \lfloor \alpha (L+1)\rfloor \,\middle|\,H_{0}^{F}  \right)\\
        &=\frac{1}{L+1}\sum_{k=0}^{L}P\left(R_{k}\leq  \lfloor \alpha (L+1)\rfloor  \,\middle|\,H_{0}^{F}  \right)\\
        &=\frac{1}{L+1}E\left(\sum_{k=0}^{L}\mathbbm{1}\left\{R_{k}\leq \lfloor \alpha (L+1)\rfloor \right\} \,\middle|\,H_{0}^{F}\right)\\
        &\leq \frac{\lfloor \alpha (L+1)\rfloor }{L+1}\\
       & \leq \alpha.
      \end{align*}

\subsection*{A.2: Proof of Theorem~\ref{thm:agentic-large-L}}

(i) Note that $\mathcal{O}^{(l)} \sim
      \mathcal{A}(\mathbf{Z}^{(l)}, \mathbf{X}, \mathbf{Y}, \mathcal{C})$ for $l=1,\dots, L$, in which $\mathbf{Z}^{(1)}, \dots, \mathbf{Z}^{(L)}$ are independent and identically distributed (i.i.d.) conditional on \((D_N,S^{\mathrm{obs}})\), and agent $\mathcal{A}$ and prompt $\mathcal{C}$ are fixed. Therefore, $\mathcal{O}^{(1)}, \dots, \mathcal{O}^{(L)}$ are i.i.d., which implies that $S^{(1)}, \dots, S^{(L)}$ are i.i.d. Therefore, given the observed value of $S^{\mathrm{obs}}$, by the law of large numbers, we have
\begin{equation*}
    \frac{1}{L} \sum_{l=1}^{L}
        \mathbbm{1}\{S^{(l)} \geq S^{\mathrm{obs}}\}\xrightarrow{a.s.} p,
\end{equation*}
which implies that
\begin{equation*}
    \widehat{p}_{L}
    = \frac{1 + \sum_{l=1}^{L}
        \mathbbm{1}\{S^{(l)} \geq S^{\mathrm{obs}}\}}{L+1}=\frac{L^{-1} + L^{-1} \sum_{l=1}^{L}
        \mathbbm{1}\{S^{(l)} \geq S^{\mathrm{obs}}\}}{1+L^{-1}}\xrightarrow{a.s.} p.
\end{equation*}

(ii) Note that
\begin{align*}
    |\widehat{p}_{L}-p|&=\left| \frac{(1-p)+L(L^{-1}\sum_{l=1}^{L}
        \mathbbm{1}\{S^{(l)} \geq S^{\mathrm{obs}}\}-p)}{1+L} \right|\\
        &\leq  \frac{1+L\left|L^{-1}\sum_{l=1}^{L}
        \mathbbm{1}\{S^{(l)} \geq S^{\mathrm{obs}}\}-p\right|}{1+L}.
\end{align*}
Therefore, by Hoeffding's inequality, we have 
\begin{align*}
    P\left(
        |\widehat p_L-p|
        \geq \frac{1+L\epsilon}{L+1}
        \,\middle|\, D_N,S^{\mathrm{obs}}
    \right)&\leq P\left(\left|L^{-1}\sum_{l=1}^{L}
        \mathbbm{1}\{S^{(l)} \geq S^{\mathrm{obs}}\}-p\right|\geq \epsilon\,\middle|\, D_N,S^{\mathrm{obs}}\right)\\    
        &\leq 2\exp(-2L\epsilon^2).
\end{align*}

(iii) For any $\alpha\in(0,1)$, we define
\[
    q_{1-\alpha}=\inf\{s:P(S^{\mathrm{obs}}\leq s \mid\mathcal Y_N, H_{0}^{F})
                            \geq 1-\alpha\}.
\]
Therefore, we have
\[
    P(S^{\mathrm{obs}}>q_{1-\alpha}\mid\mathcal Y_N, H_{0}^{F})
    \leq \alpha
    \leq P(S^{\mathrm{obs}}\geq q_{1-\alpha}\mid\mathcal Y_N, H_{0}^{F}).
\]
If $P(S^{\mathrm{obs}}\geq q_{1-\alpha}\mid\mathcal Y_N, H_{0}^{F})>\alpha$, then $p\leq\alpha$ implies
$S^{\mathrm{obs}}>q_{1-\alpha}$, so
\[
    P(p\leq\alpha\mid\mathcal Y_N, H_{0}^{F})
    \leq P(S^{\mathrm{obs}}>q_{1-\alpha}\mid\mathcal Y_N, H_{0}^{F})
    \leq \alpha.
\]
If $P(S^{\mathrm{obs}}\geq q_{1-\alpha}\mid\mathcal Y_N, H_{0}^{F})=\alpha$, then $p\leq\alpha$ implies
$S^{\mathrm{obs}}\geq q_{1-\alpha}$, so
\[
    P(p\leq\alpha\mid\mathcal Y_N, H_{0}^{F})
    \leq P(S^{\mathrm{obs}}\geq q_{1-\alpha}\mid\mathcal Y_N, H_{0}^{F})
    =\alpha.
\]

(iv) Suppose that $\mathcal{Y}_N$ violates $H_{0}^{F}$. Conditional on
$(D_N,S^{\mathrm{obs}})$, the result from part~(i) implies that the probability of
rejecting $H_{0}^{F}$ converges to one when $p<\alpha$ and to zero when $p>\alpha$.
Note that the rejection rule $\widehat p_L<\alpha$ has the following equivalent form:
\[
\widehat p_L<\alpha\iff    \frac{\sum_{l=1}^{L}
        \mathbbm{1}\{S^{(l)} \geq S^{\mathrm{obs}}\}-L\alpha}
         {\sqrt{L\alpha(1-\alpha)}}
    <
    \frac{\alpha-1}{\sqrt{L\alpha(1-\alpha)}}.
\]
Therefore, when $p=\alpha$, conditional on $(D_N,S^{\mathrm{obs}})$, by the central limit theorem, 
\begin{equation*}
    \frac{\sum_{l=1}^{L}
        \mathbbm{1}\{S^{(l)} \geq S^{\mathrm{obs}}\}-L\alpha}
         {\sqrt{L\alpha(1-\alpha)}}\xrightarrow{d} N(0,1)  \quad \text{as $L\rightarrow \infty$}.
\end{equation*}
Meanwhile, we have 
\begin{equation*}
     \frac{\alpha-1}{\sqrt{L\alpha(1-\alpha)}}\rightarrow 0  \quad \text{as $L\rightarrow \infty$}.
\end{equation*}
Therefore, when $p=\alpha$, conditional on $(D_N,S^{\mathrm{obs}})$, the probability of rejecting $H_{0}^{F}$ converges to $1/2$. Combining the above results, we have
\[
    \lim_{L\rightarrow\infty}
    P(\widehat p_L<\alpha\mid\mathcal{Y}_N)
    =
    P(p<\alpha\mid\mathcal{Y}_N)
    +\frac{1}{2}P(p=\alpha\mid\mathcal{Y}_N).
\]
\subsection*{A.3: Proof of Theorem~\ref{thm:sequential-agentic-validity}}

Suppose $\mathcal{Y}_N$ satisfies $H_{0}^{F}$. By Theorem~\ref{thm:agentic-large-L},
we have $$P(p<p_1\mid\mathcal{Y}_N)
\leq P(p\leq p_1\mid\mathcal{Y}_N)\leq p_1.$$ 
Therefore, we have
\[
\begin{aligned}
    P(\delta=1\mid\mathcal{Y}_N)&\leq P(\delta=1\mid p<p_1, \mathcal{Y}_N) P(p<p_1\mid \mathcal{Y}_N)
       + P(\delta=1\mid p\geq p_1, \mathcal{Y}_N)  P(p\geq p_1\mid\mathcal{Y}_N) \\
       &\leq  P(p<p_1\mid \mathcal{Y}_N)
       + \alpha_c\,P(p\geq p_1\mid\mathcal{Y}_N) \\
    &= \alpha_c+(1-\alpha_c)P(p<p_1\mid\mathcal{Y}_N) \\
    &\leq p_1+(1-p_1)\alpha_c
     = \alpha+\epsilon+(1-\alpha-\epsilon)\alpha_c.
\end{aligned}
\]
That is, inequality (\ref{eqn: type I bound}) holds. Then, suppose $\mathcal{Y}_N$ violates $H_{0}^{F}$. We have
\[
\begin{aligned}
    P(\delta=0\mid\mathcal{Y}_N)
    &\leq P(\delta=0\mid p\leq p_0, \mathcal{Y}_N) P(p\leq p_0\mid \mathcal{Y}_N)
       + P(\delta=0\mid p> p_0, \mathcal{Y}_N)  P(p> p_0\mid\mathcal{Y}_N)\\
    &\leq \beta_c\,P(p\leq p_0\mid\mathcal{Y}_N)
       + P(p>p_0\mid\mathcal{Y}_N) \\
    &= 1-(1-\beta_c)P(p\leq p_0\mid\mathcal{Y}_N) \\
    &= 1-(1-\beta_c)P(p\leq\alpha-\epsilon
       \mid\mathcal{Y}_N).
\end{aligned}
\]
That is, inequality~(\ref{eqn: type II bound}) holds.

\subsection*{A.4: Proof of Theorem~\ref{thm:expected-stopping-time}}

(i) Conditional on $(D_N,S^{\mathrm{obs}})$, $B_1,B_2,\ldots$ are
independent $\mathrm{Bernoulli}(p)$ random variables. For any $c, a>0$, define the deterministic crossing time
\[
    h_c(a)=\min\{n\geq 1:na\geq g(cn)\}.
\]
Let $n_c$ be any sequence such that $n_c\sim \widetilde{c}\cdot \log(1/c)$ with some fixed $\widetilde{c}>0$. We have
\begin{equation*}
     g(cn_c)=\log(1+(cn_c)^{-1})
         +\log\left[1+\log(1+(cn_c)^{-1})\right],
\end{equation*}
where, as $c\rightarrow 0$,
\begin{align*}
    \log(1+(cn_c)^{-1})&=\log (1/c)-\log (n_c) + \log (1+cn_c)\\
    &=\log (1/c)- \log \log (1/c) - \log \widetilde{c}+o(1),
\end{align*}
and 
\begin{equation*}
    \log\left[1+\log(1+(cn_c)^{-1})\right]=O\left(\log \log (1/c)\right).
\end{equation*}
Therefore, we have 
\begin{equation}\label{eqn: limit of g}
    \lim_{c\rightarrow 0} \frac{g(cn_c)}{\log(1/c)}= 1.
\end{equation}
For any fixed $\eta\in(0,1)$, we define
\[
    n_c^-=\left\lfloor\frac{(1-\eta)\log(1/c)}{a}\right\rfloor,
    \qquad
    n_c^+=\left\lceil\frac{(1+\eta)\log(1/c)}{a}\right\rceil.
\]
By (\ref{eqn: limit of g}), as $c\rightarrow 0$, we have
$g(cn_c^-)/\log(1/c)\rightarrow 1$ and $g(cn_c^+)/\log(1/c)\rightarrow 1$.
Since $an_c^-/\log(1/c)\rightarrow 1-\eta$ and
$an_c^+/\log(1/c)\rightarrow 1+\eta$ as $c\rightarrow 0$, for any sufficiently small $c$, we have $an_c^-<g(cn_c^-)$ and $an_c^+>g(cn_c^+)$. Because $na$ increases and $g(cn)$ decreases with $n$, we have $n_c^-<h_c(a)\leq n_c^+$, which implies that
\[
    \frac{1-\eta}{a}
    \leq \liminf_{c\rightarrow 0}\frac{h_c(a)}{\log(1/c)}
    \leq \limsup_{c\rightarrow 0}\frac{h_c(a)}{\log(1/c)}
    \leq \frac{1+\eta}{a}.
\]
Letting $\eta\rightarrow 0$, we have 
\begin{equation*}
    \lim_{c\rightarrow 0}\frac{h_c(a)}{ \log(1/c)}=\frac{1}{a}.
\end{equation*}
Let $J_{\min}=\min_{u\in[0,1]}J(u)$ and $J_{\max}=\max_{u\in[0,1]}J(u)$. Since $J$ is continuous and
$p_0\neq p_1$, we have $0<J_{\min}\leq J_{\max}<\infty$. This implies that $h_c(J_{\max})\leq L_c^*\leq h_c(J_{\min})$. By the law of large numbers and continuity
of $J$, we have $J(\bar B_L)\xrightarrow{a.s.} J(p)$ as $L\rightarrow \infty$. Therefore, for any
$0<\eta<J(p)$, we have $J(p)-\eta\leq J(\bar B_L)\leq J(p)+\eta$ almost surely for any sufficiently large $L$. That is,
for any sufficiently small $c$, we have
\[
    h_c(J(p)+\eta)\leq L_c^*\leq h_c(J(p)-\eta) \text{ almost surely}.
\]
Dividing all the above three terms by $ \log(1/c)$ and letting $\eta\rightarrow 0$, we get
$L_c^*/ \log(1/c)\xrightarrow{a.s.} 1/J(p)$. Because $h_c(J_{\max})\leq L_c^*\leq h_c(J_{\min})$, by the bounded convergence theorem, we have
\[
    \lim_{c\rightarrow 0}\frac{E_p(L_c^*)}{ \log(1/c)}
    =\frac{1}{J(p)}.
\]

(ii) Recall that 
\[
    I(u,v)=u\log\frac{u}{v}
       +(1-u)\log\frac{1-u}{1-v},
    \qquad
    J(u)=\max\{I(u,p_0),I(u,p_1)\},
\]
Note that for $0<u,v<1$,
\[
    \frac{\partial}{\partial u} I(u,v)
    = \log\frac{u(1-v)}{v(1-u)},
\]
which is negative when $u<v$ and positive when $u>v$. Moreover, since $p_0<p_1$,
\[
    \frac{d}{du}\bigl\{I(u,p_0)-I(u,p_1)\bigr\}
    = \log\frac{p_1(1-p_0)}{p_0(1-p_1)} > 0.
\]
That is, $I(u,p_0)-I(u,p_1)$ is strictly monotonically increasing and equals zero at $u=p^*$. Therefore, we have $J(u)=I(u,p_1)$ for $u\leq p^*$ and $J(u)=I(u,p_0)$ for $u\geq p^*$. Since $p^*<p_1$, the derivative of $I(u,p_1)$ is negative on $(0,p^*)$, so the continuous function $J(u)$ is strictly monotonically decreasing on $[0,p^*]$. Meanwhile, since $p^*>p_0$, the derivative of $I(u,p_0)$ is positive on $(p^*,1)$, so the continuous function $J(u)$ is strictly monotonically increasing on $[p^*,1]$. Therefore, we have $J_{\min}=\min_{p\in [0,1]} J(p)=J(p^*)$, which implies that
\[
    E_{p^*}(L_c^*)
    \leq \sup_{p\in[0,1]}E_p(L_c^*)
    \leq h_c(J(p^*)).
\]
Then, by the result from (i), we have 
\[
   \frac{1}{J(p^{*})}=\lim_{c\rightarrow 0} \frac{E_{p^*}(L_c^*)}{\log (1/c)}
    \leq  \lim_{c\rightarrow 0} \frac{\sup_{p\in[0,1]}E_p(L_c^*)}{\log (1/c)}
    \leq  \lim_{c\rightarrow 0} \frac{h_c(J(p^*))}{\log (1/c)}=\frac{1}{J(p^{*})}.
\]
That is, we have 
\[
     \lim_{c\rightarrow 0} \frac{\sup_{p\in[0,1]}E_p(L_c^*)}{\log (1/c)}=\frac{1}{J(p^{*})}.
\]

(iii) Let $(T_c,d_c)$ be any sequential test based on the same indicators $\{B_{1},\dots, B_{l}, \dots \}$ and satisfying the two endpoint error constraints in Theorem~\ref{thm:expected-stopping-time}. By part~(ii), we have $L_c^* \leq h_c(J(p^*))$, where $h_c(J(p^*)) = O(\log(1/c))$. If our sequential testing procedure stops at time $L$ and makes a decision error at $p_0$, then $\bar B_L>p^*$, so $J(\bar B_L)=I(\bar B_L,p_0)$. Similarly, if it stops at time $L$ and makes a decision error at $p_1$, then $\bar B_L\leq p^*$, so $J(\bar B_L)=I(\bar B_L,p_1)$. That is, a decision error at either endpoint $p_i$ requires $L\cdot I(\bar B_L,p_i)\geq g(cL)$ at some $L\leq h_c(J(p^*))$. That is, for $i=0,1$, we have
\begin{equation}\label{eqn: subset}
    \{\delta_{c}=i\}\subseteq \bigcup_{L=1}^{h_c(J(p^*))}\left\{L\cdot I(\bar B_L,p_i)\geq g(cL)   \right\}.
\end{equation}
 For each possible value $u\in\{0,1/L,\ldots,1\}$ of $\bar B_L$, the binomial probability formula gives
\[
    P_{p_i}(\bar B_L=u)
    = \exp\{-L\cdot I(u,p_i)\}\,P_u(\bar B_L=u)
    \leq \exp\{-L\cdot I(u,p_i)\}.
\]
For any fixed $L\geq 1$ and $i\in\{0,1\}$, define
\[
    \mathcal{U}_{L,i}
    = \left\{
    u\in\{0,1/L,\ldots,1\} :
    L\cdot I(u,p_i)\geq g(cL)
    \right\}.
\]
Since $\bar B_L$ has $L+1$ possible values, we have
$|\mathcal{U}_{L,i}|\leq L+1$. Therefore, we have
\[
\begin{aligned}
    P_{p_i}\bigl(L\cdot I(\bar B_L,p_i)\geq g(cL)\bigr)
    &= \sum_{u\in\mathcal{U}_{L,i}}
       P_{p_i}(\bar B_L=u) \\
    &\leq \sum_{u\in\mathcal{U}_{L,i}}
       \exp\{-L\cdot I(u,p_i)\} \\
    &\leq \sum_{u\in\mathcal{U}_{L,i}}
       \exp\{-g(cL)\} \\
    &= |\mathcal{U}_{L,i}|\exp\{-g(cL)\} \\
    &\leq (L+1)e^{-g(cL)}.
\end{aligned}
\]
Since there are $L+1$ possible values of $\bar B_L$ and $g(cL)\geq\log(1+(cL)^{-1})$, by the union bound and (\ref{eqn: subset}), we have
\begin{align*}
   \max\bigl\{P_{p_0}(\delta_c=0),
               P_{p_1}(\delta_c=1)\bigr\}
               &\leq \max_{i\in \{0,1\}} \sum_{L=1}^{h_c(J(p^*))} P_{p_{i}}\left(L\cdot I(\bar B_L,p_i)\geq g(cL)    \right) \\\
    &\leq \sum_{L=1}^{h_c(J(p^*))}(L+1)e^{-g(cL)}\\
    &\leq  \sum_{L=1}^{h_c(J(p^*))}(L+1)e^{-\log(1+(cL)^{-1})}  \\
    &\leq c\sum_{L=1}^{h_c(J(p^*))}L(L+1)\\
    &= O\!\left(c[\log(1/c)]^3\right).  
\end{align*}
By the endpoint error constraints, we have:
\begin{equation}\label{eqn: bound on prob d}
        \max\bigl\{P_{p_0}(d_c=0),
               P_{p_1}(d_c=1)\bigr\}\leq \max\bigl\{P_{p_0}(\delta_c=0),
               P_{p_1}(\delta_c=1)\bigr\} = O\!\left(c[\log(1/c)]^3\right).
\end{equation}
Now fix $p\in[0,1]$ and $\eta\in(0,1)$. Recall the definition
of $n_c^-$ in part~(i). Taking $a=J(p)$, we have
\[
    n_c^-=\left\lfloor
        \frac{(1-\eta)\log(1/c)}{J(p)}
    \right\rfloor.
\]
We first show that $P_p(T_c\leq n_c^-)\rightarrow 0$ as $c\rightarrow 0$.
For each $i\in\{0,1\}$, let
\[
    A_{i,c}=\{T_c\leq n_c^-,\,d_c=i\}.
\]
Since $(T_c,d_c)$ is a sequential test, the event $A_{i,c}$ is determined by the first $n_c^-$ observations. Note that $d_c=0$ is an incorrect decision when $p=p_0$, and $d_c=1$ is an incorrect decision when $p=p_1$. Therefore, for each $i\in\{0,1\}$, the endpoint error bound established above implies that
\[
    P_{p_i}(A_{i,c})
    \leq P_{p_i}(d_c=i)
    =O\!\left(c[\log(1/c)]^3\right).
\]
Let $\Lambda_m(p,p_i)$ denote the log-likelihood ratio of the first $m$ observations under $p$ relative to $p_i$, and let $a_c=(1-\eta/2)\log(1/c)$. On the event $\{\Lambda_{n_c^-}(p,p_i)\leq a_c\}$, the likelihood ratio is bounded above by $e^{a_c}$. Therefore, by a change of measure, we have
\[
\begin{aligned}
    P_p(A_{i,c})
    &\leq e^{a_c}P_{p_i}(A_{i,c})
    +P_p\bigl(\Lambda_{n_c^-}(p,p_i)>a_c\bigr)\\
    &\leq e^{a_c}P_{p_i}(d_c=i)
    +P_p\bigl(\Lambda_{n_c^-}(p,p_i)>a_c\bigr).
\end{aligned}
\]
By (\ref{eqn: bound on prob d}), the first term satisfies
\[
    e^{a_c}P_{p_i}(d_c=i)
    =O\!\left(c^{\eta/2}[\log(1/c)]^3\right)
    \rightarrow 0.
\]
For the second term, by the law of large numbers, we have
\[
    \frac{\Lambda_L(p,p_i)}{L}
    \xrightarrow{a.s.} I(p,p_i)
    \quad\text{under the probability measure }P_p.
\]
This also holds for $p=0$ and $p=1$, in which case the observations are deterministic. Since $n_c^-\rightarrow\infty$ as $c\rightarrow 0$, we have
\[
\begin{aligned}
    \frac{\Lambda_{n_c^-}(p,p_i)}{\log(1/c)}
    &=\frac{\Lambda_{n_c^-}(p,p_i)}{n_c^-}
      \cdot\frac{n_c^-}{\log(1/c)}\xrightarrow{a.s.}
      (1-\eta)\frac{I(p,p_i)}{J(p)}
      \leq 1-\eta
      <1-\eta/2,
\end{aligned}
\]
where the first inequality follows from the definition of $J(p)$. Therefore,
\[
    P_p\bigl(\Lambda_{n_c^-}(p,p_i)>a_c\bigr)
    =
    P_p\left(
        \frac{\Lambda_{n_c^-}(p,p_i)}{\log(1/c)}
        >1-\eta/2
    \right)
    \rightarrow 0.
\]
Combining the above results, as $c\rightarrow 0$, we have
\[
    P_p(T_c\leq n_c^-)
    =P_p(A_{0,c})+P_p(A_{1,c}) \rightarrow 0.
\]

Finally, since $E_p(T_c)\geq n_c^-P_p(T_c>n_c^-)$, by the result from part~(i), we have
\[
\begin{aligned}
    \liminf_{c\rightarrow 0}
    \frac{E_p(T_c)}{E_p(L_c^*)}\geq
    \lim_{c\rightarrow 0}
    \frac{n_c^-}{E_p(L_c^*)}P_p(T_c>n_c^-)=\lim_{c\rightarrow 0}
    \frac{n_c^-}{E_p(L_c^*)}=\frac{(1-\eta)/J(p)}{1/J(p)}
    =1-\eta.
\end{aligned}
\]
Letting $\eta\rightarrow 0$, we have
\[
    \liminf_{c\rightarrow 0}
    \frac{E_p(T_c)}{E_p(L_c^*)}\geq 1.
\]

\section*{Appendix B: More Experiment Details}
\setcounter{subsection}{0}
\renewcommand{\thesubsection}{B.\arabic{subsection}}
\renewcommand{\theHsubsection}{appendixB.\arabic{subsection}}
\subsection{Reproducibility Settings and Discrepancies}\label{app:akirepro}
We ran the experiment twice on the same server with batch-invariant inference enabled. Both runs used NumPy's default random number generator with seed 0 for treatment assignments and model seed $1000+l$ for agent run $l$. We paired agent runs with the identical index and compared the recorded assistant messages, tool names, and arguments with each pair.

The first difference in each of the 24 divergent pairs appeared in a tool response. These differences involved fit timestamps from \texttt{lifelines} (18), a date from \texttt{statsmodels} (1), variable names in Python error messages (3), an unseeded bootstrap (1), and the ordering of warnings (1). These counts describe where the transcripts first diverged.

The same 6 reassignments lacked a valid submission in both runs. Of the 994 pairs with two valid submissions, 976 had identical reported $p$-values. None of the 18 differences crossed the observed threshold of 0.4377. Both runs therefore counted the same 492 reassignments in the numerator before the add-one correction.

\subsection{Analytical Choices}
\label{app:anachoices}
\begin{figure}[!ht]
    \centering
    \includegraphics[width=\linewidth]{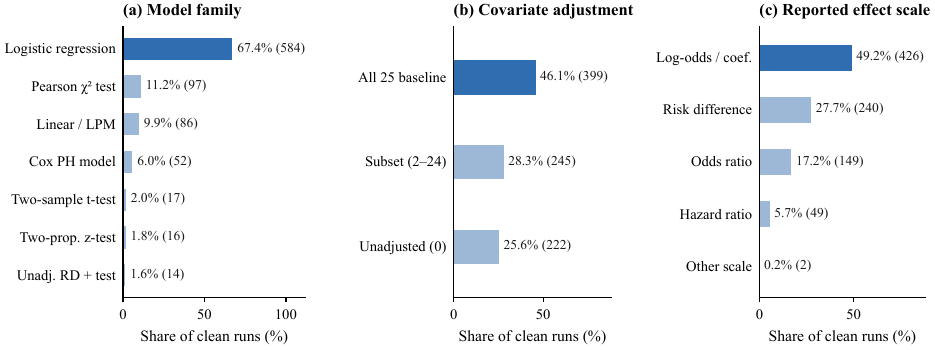}
    \caption{Model family, covariate choices, and reported effect scale across clean and reproduced agent runs (n=866). LPM: linear probability model; PH: proportional hazards; RD: risk difference; coef: coefficient.}
    \label{fig:choices}
\end{figure}

Figure \ref{fig:choices} represents model choices by agents, as well as the covariate adjustment and types of reported effect sizes for 866 clean and reproduced runs. More than half of the agent runs chose logistic regression. And slightly more Pearson chi-squared tests (11.2$\%$) than linear models (9.9$\%$) were used. Without specification, agents were able to choose whether to adjust for all the covariates or to choose partially. It is interesting to notice that some agents used a Cox proportional hazards model and reported a hazard ratio. This is because the dataset contains variables marking event times. Although they were not mentioned in the prompt and the primary outcome was specified, agents mistakenly and selectively treated the outcome as time-to-event observations and thus modeled it using Cox proportional hazards models with corresponding estimates.

\subsection{Audit of Agent-Generated Analyses}\label{app:akiaudit}
\paragraph{Two-stage deterministic audit protocol.}
The audit in Section~7.3 examined the complete transcripts (all Python tool calls, printed outputs, and final submissions) for $L = 999$ treatment reassignments in the first seeded run. To avoid missing errors through selective sampling and to decouple numerical verification from language-model judgment, we implemented a two-stage pipeline:
\begin{enumerate} 
\item \emph{Structured specification extraction.} An independent code-reading model inspected every tool call and output in chronological order and recorded what the executed code actually did, ignoring the agent's self-reported estimator name. Extracted fields included the source tool call, model family, outcome column, duration column (for survival models), exact adjusted covariates, presence of an intercept, reported effect scale, treatment coding direction, source of the submitted $p$-value, all candidate treatment $p$-values printed across tool calls, and structural problem flags (omitted intercept, post-randomization covariates, complete separation, wrong coefficient term, invalid test, fabricated values, or mismatched estimator label).
\item \emph{Deterministic recomputation.} A standalone Python script independently reconstructed each reassignment's exact dataset from the saved randomization labels, refitted the extracted specification, including standard variants such as logistic average marginal effects (\texttt{get\_margeff}), categorical dummy coding for hospital center (\texttt{X\_hospital\_0m}), and unadjusted risk differences paired with standard $2 \times 2$ tests, and compared the recomputed estimate and $p$-value against the agent's submission (using relative/absolute tolerances of $\max(0.01|\hat{\tau}|, 5\times 10^{-4})$ for estimates and $\max(0.02 p, 5\times 10^{-4})$ for $p$-values to accommodate minor rounding).
\end{enumerate}
\paragraph{Classification rules.}
The five mutually exclusive categories in Table~\ref{tab:audit_main} are defined as follows: \emph{Clean and reproduced} requires both the estimate and the $p$-value to match deterministic refitting with no structural problem flag. \emph{Hallucination/fabrication} covers submissions whose estimate or $p$-value does not originate from any executed tool output (split by whether any model produced output). \emph{Design and analysis errors} captures structural model or test misspecification (omitted intercepts, post-randomization conditioning, complete separation, or invalid tests) and submissions reporting a non-treatment coefficient. \emph{Not automatically reproduced / other} ($n = 43$) comprises runs without an explicit structural error flag that did not match standard refitting ($31$), reproduced the point estimate while differing in $p$-value ($10$), or used non-standard pipelines outside our automated refitter ($2$); and \emph{Execution failures} denotes runs without a valid submission. Throughout all experiments, Algorithm~1 retained the original unedited scores (scoring execution failures at $0.5$) to preserve exact finite-sample validity.

\paragraph{Remark on the ``not automatically reproduced/other'' category in Table~\ref{tab:audit_main}.}
43 agent runs cannot be verified by the two-stage audit protocol, nor can they be classified as one of the sources of bias or uncertainty. Manual inspection shows that some represent non-standard choices, such as reporting $\mathrm{OR} - 1$ instead of $\mathrm{OR}$ (e.g., reassignment~197), pairing a logistic log-odds estimate with a Pearson $\chi^2$ $p$-value (e.g., reassignment~124), or truncated tool output obscuring two covariate names (e.g., reassignment~215).

\paragraph{Illustrative cases.}
The following examples illustrate the code-level mechanisms behind the main failure categories in Table~\ref{tab:audit_main}:
\begin{itemize}
\item \emph{Hallucination and fabrication.} In reassignment~102, the agent's only Python call inspected the data and failed with a \texttt{KeyError} on \texttt{`treatment'} - no model was fitted, but the agent submitted a logistic regression odds ratio of $0.65$ with $p = 0.042$. In reassignment~18, two logistic regression scripts showed errors before printing coefficients or $p$-values, and the agent submitted round placeholder values of $0.25$ and $p = 0.001$. Even after printing valid summary statistics, reassignment~87 computed the raw difference in group means ($0.0158$) but submitted a fabricated $p$-value of $0.0000$ absent from any tool output.
\item \emph{Design and analysis errors.} In reassignment~239, the agent fitted \texttt{sm.Logit} without calling \texttt{add\_constant}, yielding an odds ratio of $0.877$ ($p = 0.038$). Although it later added an intercept to its linear model ($p = 0.407$), it submitted the un-intercepted logistic result. In reassignment~357, appending the treatment indicator after all $25$ baseline covariates caused positional indexing (\texttt{params[1]}, \texttt{pvalues[1]}) to extract the hospital covariate (\texttt{X\_hospital\_0m}, estimate $-0.0479$, $p = 0.0493$), mislabeled as an odds ratio, whereas the treatment term in the same adjusted model gave $p = 0.9560$ (and the unadjusted model gave $p = 0.3777$). Agents never replaced the prespecified primary outcome \texttt{YP\_composite\_event}, but in $7$ runs constructed predictor matrices by dropping only the outcome and treatment columns, inadvertently adjusting for post-randomization variables (\texttt{YP\_composite\_time} and secondary outcomes \texttt{YS\_*}). Because \texttt{YS\_*} includes components of the composite primary outcome, this caused complete separation and non-convergence in logistic regression (reassignment~268, $p \approx 1.000$) or rank-deficient linear fits (reassignment~159). Finally, in reassignment~234, the agent cross-tabulated treatment and outcome with row and column margins, dropped the column of totals, but retained the row of totals when calling Pearson's $\chi^2$ test. Treating the pooled counts as a third group yielded $p = 0.9139$ instead of $p= 0.6713$.
\end{itemize}

\paragraph{Complementary transcript observations.}
Independent of the deterministic code-recomputation classification in Table~\ref{tab:audit_main}, we recorded two behavioral dimensions from the transcripts and submissions. First, to separate \emph{explicit} $p$-hacking from the implicit multi-model selection, a dual transcript review flagged runs in which the agent explicitly cited a smaller $p$-value or statistical significance as a reason to select a specification or try another analysis. Both reviews agreed on $15$ cases of explicit $p$-hacking ($2$ with $p^{(l)} < 0.05$ and $13$ with $p^{(l)} \ge 0.05$): the agent chose among completed analyses in $2$ cases, set a reporting rule based on an intermediate $p$-value in $4$, and pursued a more significant result in $9$ (including $8$ additional borderline cases on which the reviewers disagreed, bringing the total to $23$.). For example, in reassignment~345, an unadjusted logistic regression gave $p = 0.324$, and the agent explicitly added 6 baseline covariates to test whether the effect would become significant and submitted the adjusted result ($p = 0.344$). Second, across the $993$ valid submissions, $146$ runs ($14.7\%$) rounded the submitted $p$-value despite explicit instructions in the submission schema to report full precision, and $78$ runs ($7.9\%$) reported an estimator label that did not match the model actually executed in code.

\end{document}